\documentclass[9pt,twocolumn,twoside]{opticajnl}
\journal{opticajournal} % use for journal or Optica Open submissions
\setboolean{shortarticle}{true}
\usepackage{lineno}
\usepackage{graphicx}
\usepackage{caption}
\usepackage{orcidlink}
\usepackage{cuted}
\usepackage{capt-of}

\title{Deep Learning Classification of Single-Photon and Pseudothermal Light from Time-Resolved Detector Signals}

\author[1]{Sita Dawanse \orcidlink{0000-0002-2364-2781}}
\author[1,2]{Manon P. Bart \orcidlink{0000-0002-6791-4232}}
\author[1,3]{Nicholas J. Savino}
\author[1,*]{Ryan T. Glasser}

\affil[1]{Department of Physics and Engineering Physics, Tulane University, New Orleans, Louisiana 70118, USA}
\affil[2]{Department of Physics, University of Namur, Namur, Belgium}
\affil[3]{Menlo Systems Inc., Boulder, Colorado 80301 USA}

\affil[*]{rglasser@tulane.edu}

\begin{abstract}

Reliable single-photon sources are essential for quantum key distribution, photonic quantum computing, and quantum free-space optical (FSO) links, yet generating true single-photon states remains challenging and verifying source quality conventionally relies on higher-order correlation measurements that require long acquisition times. Here we show that a one-dimensional convolutional residual network (1D-ResNet) can identify the photon statistics of a light source directly from raw, time-resolved analog voltage traces recorded by two single-photon detectors. Using segments of only 40~$\mu$s, the network distinguishes single-photon from pseudothermal light with a mean validation accuracy of 98.4\% and resolves five single-photon/pseudothermal mixing ratios with 95.3\% accuracy. This approach offers a route toward rapid, in situ monitoring of photon-source quality in quantum communication and computation systems.

\end{abstract}

\setboolean{displaycopyright}{false} % Do not include copyright or licensing information in submission.

\begin{document}

\nolinenumbers % Turn off line numbering for Optica Open preprint submissions.

\maketitle

%%%%%===================================================================%%%%%
%%%%%===================================================================%%%%%
%%%%%===================================================================%%%%%

\section{Introduction}

Free-space optical (FSO) communication is a promising platform for next-generation wireless networks, offering high bandwidth, low latency, and enhanced security ~\cite{andrews2005laser,hemmati2006deep,khalighi2014survey}. Applications range from last-mile terrestrial links to satellite-to-ground, intersatellite, and space-based quantum networks~\cite{khalighi2014survey,toyoshima2005trends,hemmati2020near,liao2017satellite}. However, atmospheric turbulence, beam wander, and absorption introduce intensity fluctuations that degrade signal quality, particularly at the single-photon level, where they complicate the detection and interpretation of quantum signals \cite{bart2025classification,khalighi2014survey,tyson2022principles,belmonte2008performance,bart2023deep,ghalaii2022quantum,vasylyev2016atmospheric,caplan2008laser}. Reliable generation, manipulation, and verification of single photons therefore remain central challenges for quantum FSO communication ~\cite{Hadfield:23,lounis2005single,hadfield2009single,scarani2009security}.

Single-photon sources (SPSs) are fundamental for quantum key distribution, teleportation, and sensing, where preserving the quantum state integrity is essential for provable security~\cite{eisaman2011invited, sidhu2021advances, senellart2017high}. Because deterministic sub-Poissonian sources remain technically demanding, weak coherent pulses obtained by heavily attenuating a laser are widely used as a practical substitute ~\cite{scarani2009security,goodman2015statistical}. Such states retain Poissonian photon-number statistics, however, and can expose QKD systems to photon-number-splitting attacks if not properly characterized ~\cite{Brazaola-Vicario:24,alkuwari2026resistingquantumkeydistribution}. Pseudothermal light, typically generated by scattering a laser from a rotating diffuser, instead exhibits super-Poissonian (bunched) statistics, offering a statistically distinguishable reference against which source quality can be validated ~\cite{you2020identification}.

Machine learning (ML) has substantially advanced optical quantum technologies~\cite{carleo2019machine,bart2025classification,senokosov2024quantum,cortes2020accelerating}, with notable success in quantum state discrimination, entanglement detection, and quantum state tomography~\cite{lohani2020machine,koutny2022neural,huang2025direct,quek2021adaptive}, often while reducing measurement and computational requirements. In particular, ML has been used to distinguish coherent and thermal light from photon-number distributions~\cite{you2020identification} and to classify quantum emitters from sparse autocorrelation data~\cite{kudyshev2020rapid}. These approaches, however, still operate on pre-processed photon statistics. Here we instead classify light sources directly from raw, time-resolved analog detector traces, with no photon-number reconstruction or explicit correlation measurement. Using a one-dimensional convolutional residual network (1D-ResNet), we discriminate single-photon, pseudothermal, and mixed sources from only 40~$\mu$s of data per decision, offering a data-driven route to rapid source characterization in quantum FSO systems.

%%%%%===================================================================%%%%%
%%%%%===================================================================%%%%%
%%%%%===================================================================%%%%%

\section{Experiment}
\begin{figure}[ht]
    \centering
     %\fbox{\includegraphics[width=0.95\linewidth, height=4cm]{Pseudothermal_exp.png}}
     \includegraphics[width=0.99\linewidth, height=4cm]{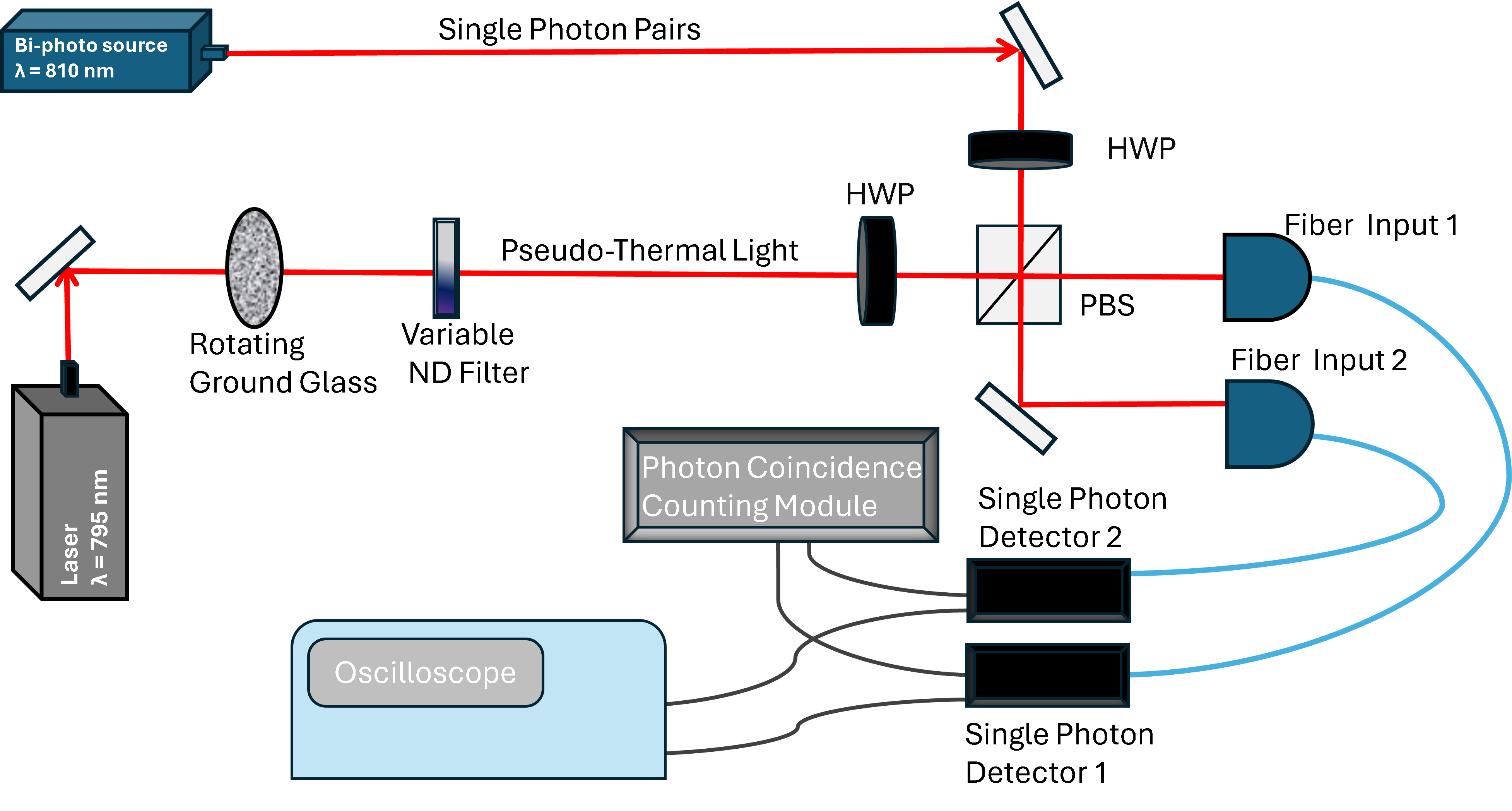}
    \captionsetup{width=0.99\linewidth}
     \caption{Experimental setup. SPDC photon pairs and pseudothermal light (795-nm laser, rotating ground glass, variable ND filter) are combined on a polarizing beam splitter (PBS) with half-wave plates (HWPs) and detected by two single-photon detectors (SPDs), read out by a coincidence counter and an oscilloscope.}
    \label{fig:single_photon_mode_setup}
\end{figure}

The experimental setup, as shown in  Fig.~\ref{fig:single_photon_mode_setup}, is designed to distinguish between single-photon and pseudo-thermal light sources based on their statistical and temporal properties. 

Photon pairs at 810~nm are generated by spontaneous parametric down-conversion (SPDC)~\cite{eisaman2011invited} using a fiber-coupled Qubitekk entangled photon source and serve as the quantum light input. In parallel, a 795-nm continuous-wave laser is scattered by a rotating ground-glass diffuser to produce pseudothermal light with randomized phase and amplitude~\cite{goodman2015statistical}, and a variable neutral-density (ND) filter attenuates it to match the count rate of the SPDC source. The two beams are combined on a PBS, and HWPs set the relative power of the quantum and classical components and ensure an equal splitting ratio between the two PBS outputs. Each output is coupled into a fiber leading to an SPD. The detector outputs are sent simultaneously to a coincidence-counting module and to an oscilloscope that records the continuous analog voltage of each channel. Data were acquired for five source configurations: pure pseudothermal (pt100), pure single-photon (sp100), and three mixtures (sp25/pt75, sp50/pt50, and sp75/pt25), where the labels denote the percentage of the total count rate contributed by each source. Each trial records both detector channels (CH1 and CH2) at 125~MS/s (8-ns resolution), yielding approximately $3\times10^{6}$ samples per channel. A separate dark-count file was recorded with both light sources blocked to characterize the background noise level. The signals were divided into non-overlapping windows of $N = 1000$, 2000, 3000, 4000, and 5000 samples, giving two-channel inputs of shape $(N,2)$. Varying $N$ identifies the shortest acquisition time at which the photon-arrival statistics remain distinguishable.

\section{Machine Learning Methods}

\begin{figure}[h!]
    \centering
    %\fbox{\includegraphics[width=0.9\linewidth,height=5cm]{Model_diagram.png}}
    \includegraphics[width=0.6\linewidth]{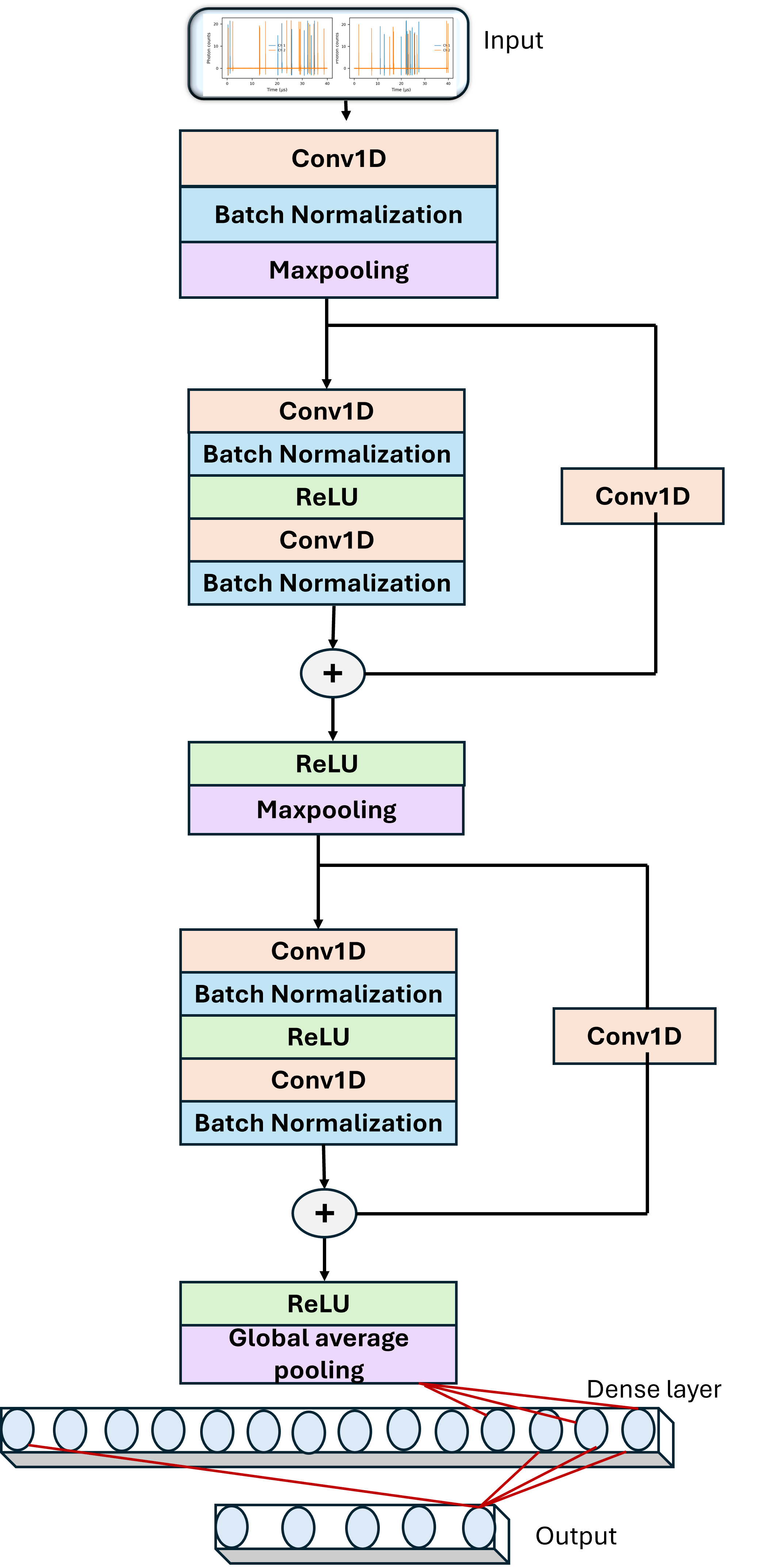}
    \captionsetup{width=0.99\linewidth}
    \caption{1D-ResNet architecture used to classify two-channel detector segments. Residual connections enable deep temporal feature extraction.}
    \label{fig:Model}
\end{figure}

The 1D-ResNet architecture, illustrated in Fig.~\ref{fig:Model}, was adopted. This architecture was chosen as residual connections improve gradient propagation and promote feature reuse~\cite{Resnet}. Each residual block learns a function $f(\mathbf{x}_k)$ of its input and outputs $\mathbf{x}_{k+1}=\mathbf{x}_k+f(\mathbf{x}_k)$. The identity path lets the signal bypass the nonlinear layers, mitigating vanishing gradients and stabilizing the training of deeper networks~\cite{he2016identity, haber2017resnet}.

\subsection*{Network Architecture}

The network begins with a one-dimensional convolutional layer of 32 filters and a kernel size of \(3 \times 1\), followed by batch normalization and max pooling.  A skip connection adds the input of the block to its output, ensuring consistent feature propagation. When the number of channels differs between layers, a \(1 \times 1\) convolution is applied to align the feature dimensions before addition. All convolutional and dense layers employ \(L_2\) regularization with \(\lambda = 10^{-3}\) to prevent overfitting. Two residual blocks containing three convolutional layers each with 64 and 128 filters, that extract higher-level temporal–spectral features. Batch normalization accelerates convergence and stabilizes learning ~\cite{2015batch}, while max-pooling reduces temporal redundancy ~\cite{2020pooling}. A global average pooling layer aggregates the extracted features, followed by a fully connected layer with 64 neurons and a dropout rate of 0.4 for regularization to prevent overfitting in deep layers~\cite{srivastava2014dropout}. The final softmax layer outputs probabilities for either two (binary) or five (multiclass) categories, depending on the classification task.

The model was trained using the Adam optimizer (\(10^{-4}\) learning rate), sparse categorical cross-entropy loss and a batch size of 128 for 100 epochs. Each segment was z-score normalized per channel. Data were split 80/20 into training and validation sets by stratified sampling, such that no validation segment is temporally adjacent to a training segment and the model was trained under the same conditions as the proposed architecture to evaluate its suitability for photon signal classification.

%%%%%===================================================================%%%%%
%%%%%===================================================================%%%%%
%%%%%===================================================================%%%%%
\section{Results}
We evaluated the baseline 1D CNN and 1D-ResNet models for binary and multiclass photon-source classification using segmented detector signals. Segment lengths ranging from 1000 to 5000 samples were tested using the same training hyperparameters. For each model, classification task, and segment length, we performed 5 independent training trials, each consisting of 100 epochs. Performance was summarized using the mean validation accuracy across the five trials.

\begin{figure}[H]
\centering
\includegraphics[width=0.95\linewidth,height=5cm]{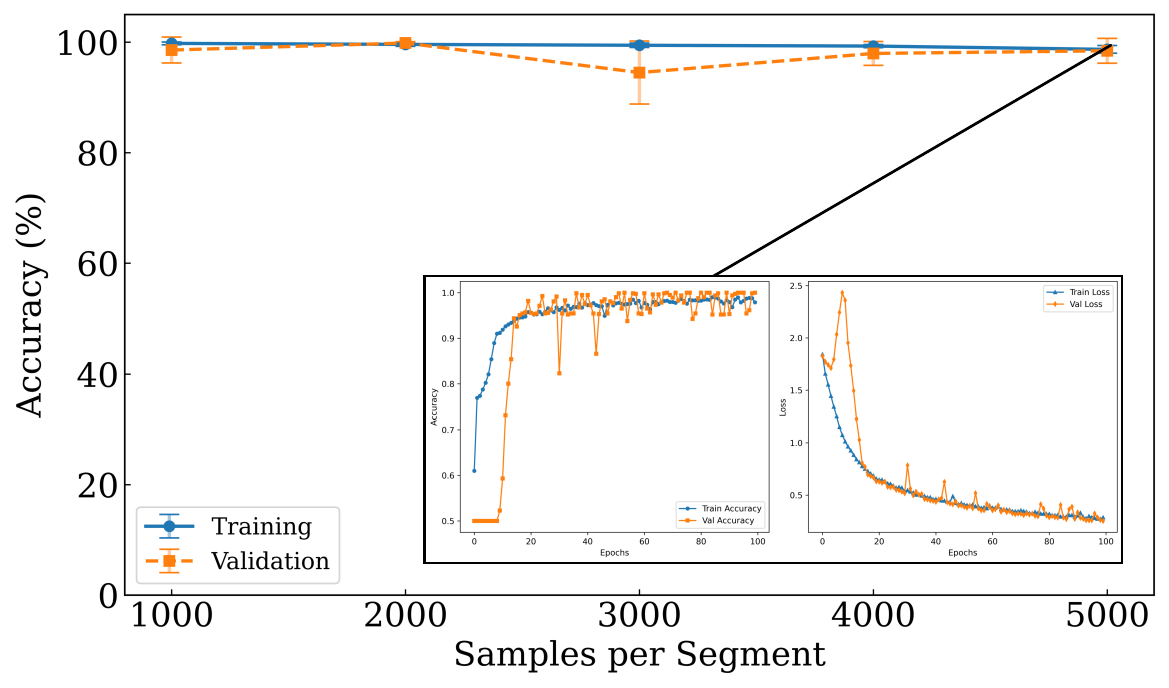}
\caption{The mean $\pm$ s.d. for the binary classification accuracy versus segment length over five runs. The training and validation curves for the 5000-sample segment is shown inset.}
\label{fig:training_binary}
\end{figure}

Figure~\ref{fig:training_binary} summarizes the binary-classification performance across segment lengths.With 5000-sample (40-$\mu$s) segments, the 1D-ResNet reaches a mean validation accuracy of $98.4\%$.

The inset learning curves reflect an overall increase in training and validation accuracy, accompanied by a decrease in their corresponding losses. Their close alignment toward the end of training suggests stable convergence with minimal overfitting.\\

Following analysis on binary classification, we next consider five-class classification among five optical states (pt100, sp25/pt75, sp50/pt50, sp75/pt25, and sp100). The results of the mean validation accuracy versus varying segment lengths is shown in  Fig.~\ref{fig:model_performance}. At 5000 samples, the 1D-ResNet reaches $95.3 \pm 4.7 \%$, compared with $87.6 \pm 13.7\%$ for the baseline CNN. Beyond stability in the final accuracy, the training and validation curves at 5000-sample segments fluctuates considerably less, as shown in Fig.~\ref{fig:model_performance}(b)--(c). Given these results, this sample segment length was utilized for further analysis.

\begin{strip}
\centering
\includegraphics[width=0.95\textwidth, trim=0 0 0 0, clip]
    {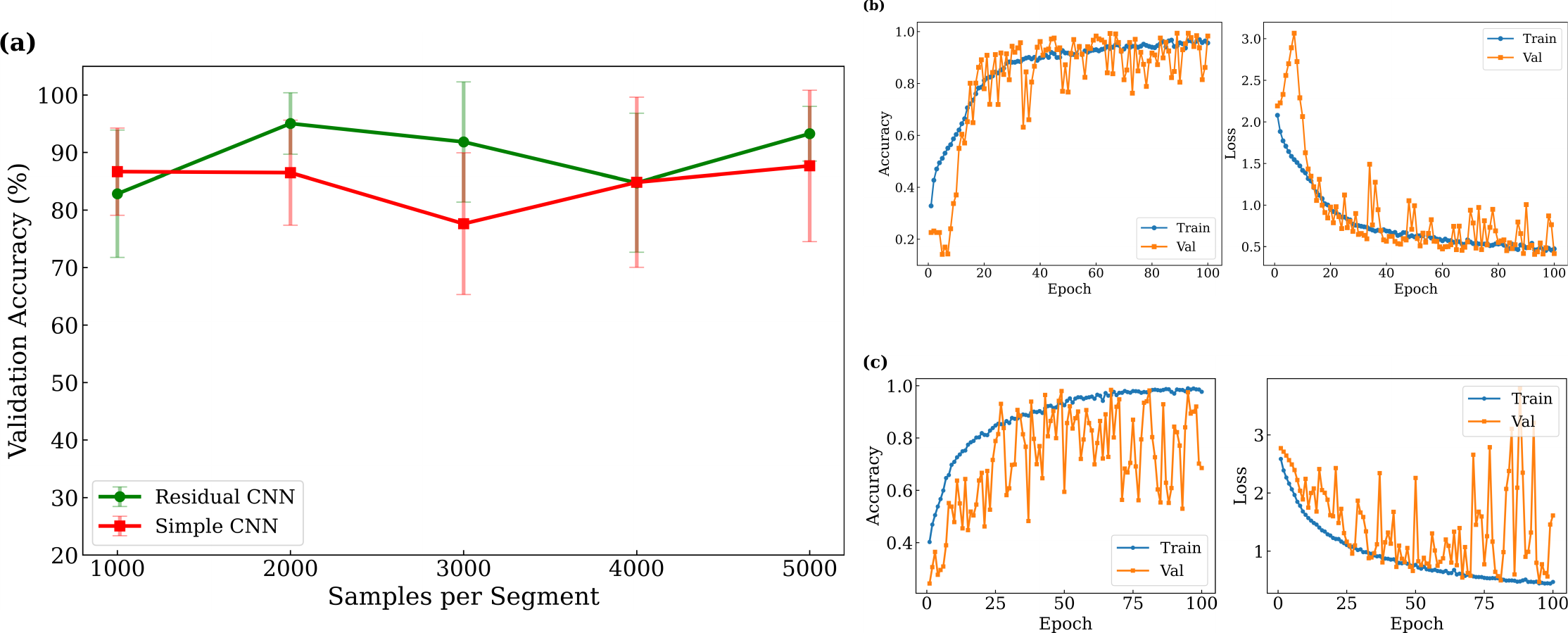}
\captionof{figure}{Multiclass performance of the 1D-ResNet and simple CNN:
(a) mean validation accuracy versus segment length;
(b) 1D-ResNet and (c) simple CNN training and validation curves for
5000-sample segments. The residual connections improve stability during
training as compared to a simple CNN. Error bars in (a) represent the
standard deviation over five runs.}
\label{fig:model_performance}
\end{strip}

%\begin{figure*}[t]
%\centering
%\includegraphics[width=0.95\textwidth, trim=0 15 0 0,clip]{combined_model_performance_journal.pdf}
%\caption{Multiclass performance of the 1D-ResNet and simple CNN: (a) mean validation accuracy versus segment length; (b) 1D-ResNet and (c) simple CNN training and validation curves for 5000-sample segments. The residual connections improve stability during training as compared to a simple CNN. Error bars in (a) represent the standard deviation over five runs.}
%\label{fig:model_performance}
%\end{figure*}

\begin{figure}[H]
\centering
\includegraphics[scale=.76, trim=0 9 0 7,clip]{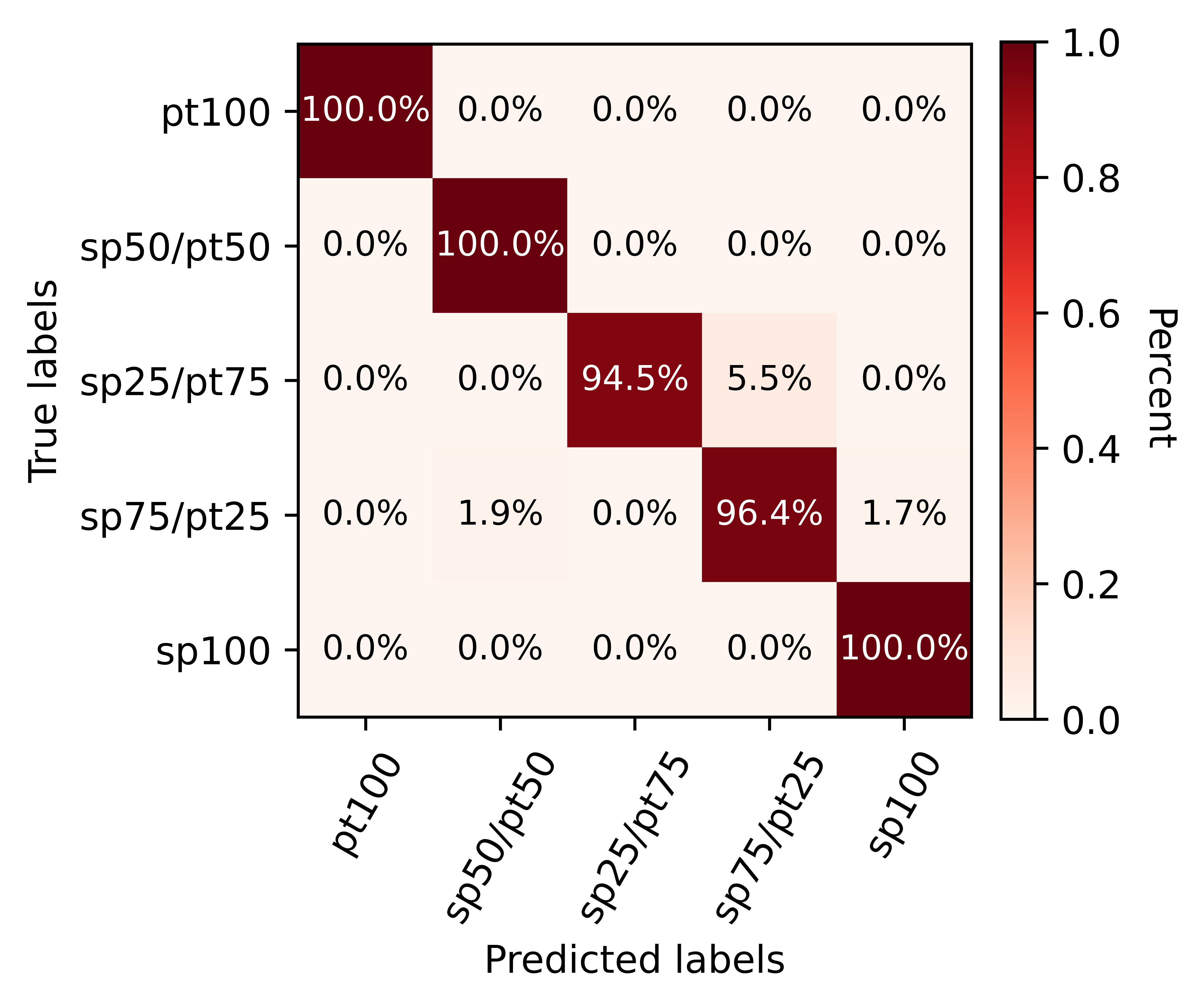}
\caption{Row-normalized confusion matrix of the 1D-ResNet for five-class classification using 5000-sample segments. Pure sources and the sp50/pt50 mixture are classified without error, and the few residual errors are confined to the intermediate mixtures. }
\label{fig:confusion_matrix}
\end{figure}

The model results can be further interpreted using the row-normalized confusion matrix shown in Fig.~\ref{fig:confusion_matrix}. The resulting confusion matrix is strongly diagonal, indicating high per-class recall across the five optical states. Both pure sources and the sp50/pt50 mixture classified without error. The remaining misclassifications involve the sp25/pt75 and sp75/pt25 mixtures, which are occasionally confused with one another and, less frequently, with neighboring mixing ratios.

\begin{figure}[H]
\centering
\includegraphics[width=\linewidth, height= 6cm]{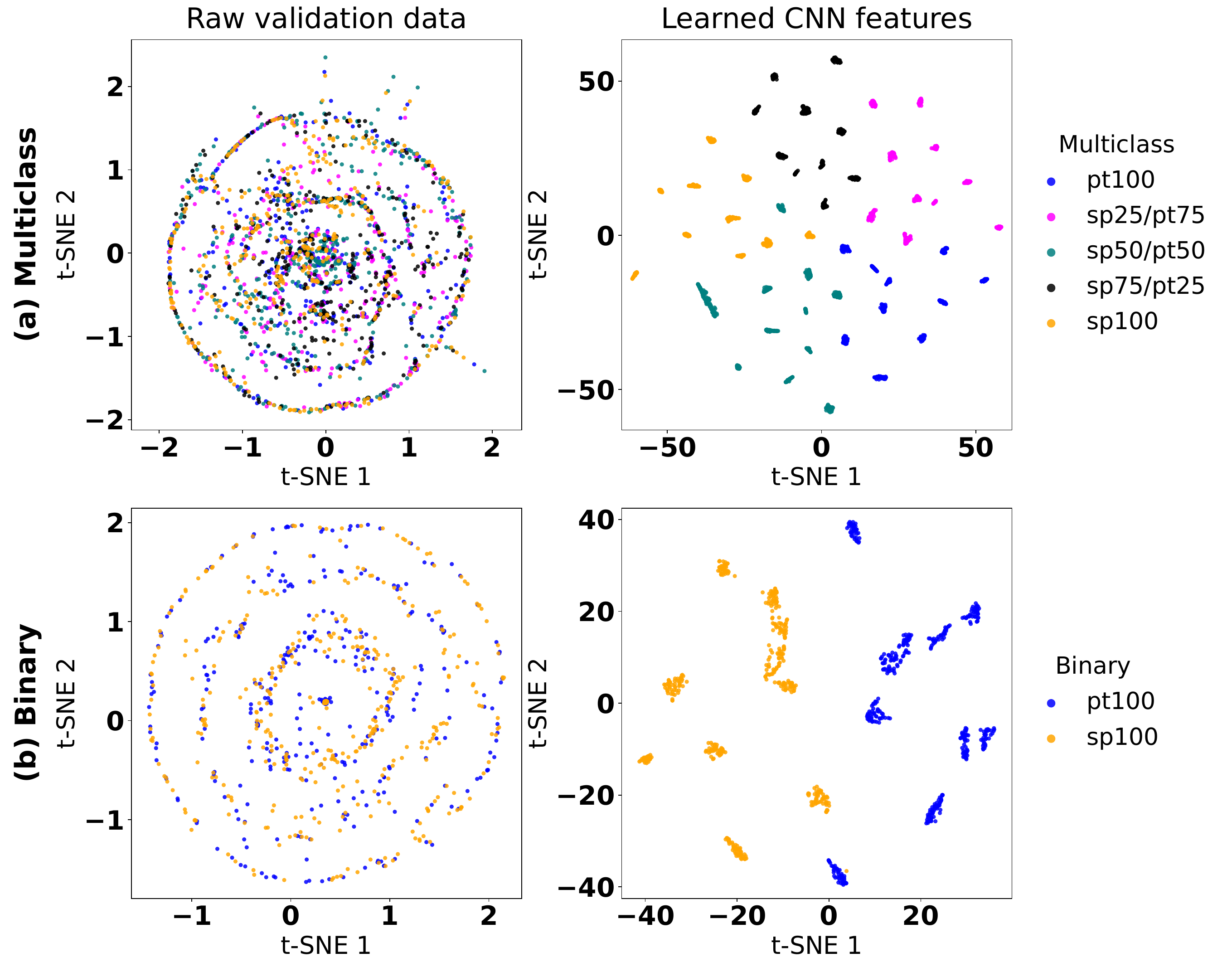}
\caption{t-SNE embeddings of the raw signals from the validation set (left) and learned 1D-ResNet features (right) for both the (a) five-class and (b) binary classification tasks.}
\label{fig:tsne_multi}
\end{figure}

\noindent Finally, we applied t-SNE ~\cite{van2008visualizing} to both the raw detector signals and the penultimate-layer activations of the 1D-ResNet for both binary and multiclass classification. The resulting t-SNE embeddings are shown in Fig.~\ref{fig:tsne_multi}. The learned-feature embeddings reveal clear class-dependent clustering, whereas embeddings of the raw signals largely overlap. This separation further exemplifies the network's ability to extract mixing-ratio-dependent features of the in the temporal photon arrival-count statistics.

\section{CONCLUSION}

\noindent We have demonstrated that a 1D-ResNet can classify experimentally generated single-photon, pseudothermal, and mixed light directly from raw, time-resolved detector traces. Using 40-$\mu$s segments, the network achieves mean validation accuracies of $98.4\pm 2.2\%$ for binary and $95.3\pm4.7\%$ for five-class classification, with the few residual errors confined to the intermediate mixtures. In contrast, the simple CNN achieves $87.6 \pm 13.7\%$ classification accuracy across trials for the multi-class task, highlighting the improved performance and stability of the residual model. Binary discrimination remains high even for 1000-sample (8-$\mu$s) segments, but performance degraded substantially for intermediate mixed-state discrimination. Longer segments chiefly benefit the discrimination of intermediate mixtures. These results show that residual convolutional networks can learn the temporal photon-count signatures that distinguish quantum and classical light, without photon-number reconstruction or an explicit correlation measurement. Because inference requires only microseconds of raw detector data, this approach addresses a practical bottleneck in quantum technologies, where source verification conventionally demands long integration times. In quantum key distribution, for example, continuous verification of photon statistics underpins source authentication and the detection of multi-photon contamination that enables photon-number-splitting attacks, making a lightweight classifier operating on the existing detector outputs able to provide such monitoring alongside key generation. More broadly, the method extends naturally to hybrid quantum-classical channels and to dynamic channel monitoring in FSO links. Future work will assess robustness to turbulence-induced fluctuations and detector variation.

\begin{backmatter}
\bmsection{Funding} National Science Foundation Graduate Research Fellowship (2139911); U.S. Department of Energy (DE-SC0024676).

\bmsection{Disclosures} The authors declare no conflicts of interest.

\bmsection{Data availability} Data underlying the results presented in this paper are not publicly available at this time but may be obtained from the authors upon reasonable request.
\end{backmatter}

%%%%%===================================================================%%%%%
%%%%%===================================================================%%%%%
%%%%%===================================================================%%%%%
\bibliography{sample.bib}
\bibliographyfullrefs{sample.bib}

\end{document}